\documentclass[aps,prb,twocolumn,floatfix,longbibliography]{revtex4-2}
\usepackage{amsmath,amssymb,graphicx}
\usepackage[colorlinks=true,allcolors=blue,pdftitle={Quantum anomalous Hall and fractional quantum anomalous Hall effects in rhombohedral graphene},pdfauthor={Sankar Das Sarma, Jacob R. Taylor}]{hyperref}
\begin{document}
\title{Quantum anomalous Hall and fractional quantum anomalous Hall effects in rhombohedral graphene}
\author{Sankar Das Sarma}
\author{Jacob R. Taylor}
\affiliation{Condensed Matter Theory Center and Joint Quantum Institute, Department of Physics, University of Maryland, College Park, Maryland 20742, USA}
\begin{abstract}
Rhombohedral graphene aligned with hexagonal boron nitride (hBN) exhibits the quantum anomalous Hall effect and the fractional quantum anomalous Hall effect at zero magnetic field. Systems exhibiting these effects are also called Chern insulators and fractional Chern insulators. A recent theory attributes these effects to a moir\'e potential that the filled valence bands imprint on the conduction electrons and demonstrates this mechanism for one of the two possible orientations of the hBN. We calculate this potential for both orientations and solve the resulting model in Hartree-Fock theory, in time-dependent Hartree-Fock theory, and by exact diagonalization. With the rigid-lattice graphene-hBN coupling used in that theory, the potentials for the two orientations have the same amplitude but different shapes. For the orientation treated there we find both the integer and the fractional Chern insulators. For the other orientation we find a topologically trivial insulator at unit filling and a charge-density wave at two-thirds filling. Experimentally, the integer and fractional Chern insulators are observed for both orientations.
\end{abstract}
\maketitle

\section{Introduction}
Rhombohedral multilayer graphene aligned with hexagonal boron nitride (hBN) is a quantum anomalous Hall insulator with Chern number $C=1$ at a filling of one electron per moir\'e cell, $\nu=1$, and shows fractional quantum anomalous Hall states at $\nu<1$, both at zero magnetic field~\cite{lu2024,lu2025,xie2025,choi2025,waters2025,aronson2025}. These observations followed those of fractional quantum anomalous Hall states in twisted MoTe$_2$~\cite{cai2023,park2023,xu2023} and of a Chern insulator in trilayer graphene on hBN~\cite{chen2020}. The possibility of zero-field quantum anomalous Hall and fractional quantum anomalous Hall effects with nontrivial topology in model 2D systems was originally predicted in Refs.~\cite{sun2011,tang2011,neupert2011}, followed by extensions to more general considerations of Chern and fractional Chern insulators in Refs.~\cite{sheng2011,regnault2011,yang2012,zhang2019}. We use the names Chern insulator and fractional Chern insulator throughout. In rhombohedral graphene these states appear when a perpendicular displacement field pushes the conduction electrons to the layer farthest from the aligned hBN. On that layer the moir\'e potential is negligible, the bands are those of rhombohedral graphene~\cite{zhang2010,koshino2009}, and band theory predicts a metal. Hartree-Fock theory instead gives a $C=1$ insulator at $\nu=1$~\cite{dong2024ahc,dong2024,zhou2024,guo2024,huang2024a,huang2025,kwan2023}, and it does so even without a moir\'e potential, in which case the insulator is an anomalous Hall crystal that breaks translation symmetry spontaneously~\cite{dong2024ahc,dong2024,zhou2024,huang2024a,kwan2023,soejima2024,tan2024,zeng2024,dong2024stab,patri2024}. This crystal is fragile against correlations beyond mean-field theory~\cite{yu2025} and has elastic instabilities~\cite{desrochers2026}, and the observed states occur in hBN-aligned samples at fillings set by the moir\'e cell. The question is therefore what role the moir\'e potential plays.

\begin{figure}[tbp]
\includegraphics[width=0.85\columnwidth]{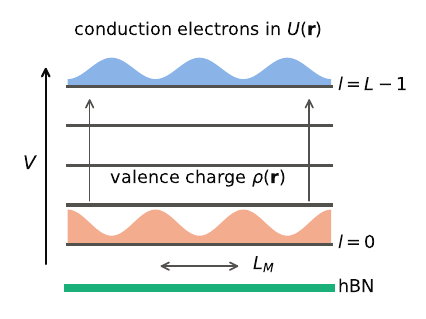}
\caption{Geometry of the model. The horizontal lines are the graphene layers $l=0,\dots,L-1$ and the green bar is the hBN. The interlayer potential $V$ (thick arrow) confines the filled valence bands to the layer $l=0$ next to the hBN and the conduction electrons (blue) to the far layer $l=L-1$. The moir\'e coupling to the hBN modulates the valence charge density $\rho(\mathbf r)$ (orange) with the moir\'e period $L_M$, and the electrostatic potential $U(\mathbf r)$ of this charge (thin arrows) acts on the conduction electrons.}
\label{fig:schematic}
\end{figure}

Regnault \emph{et al.}~\cite{capacitor} proposed that the filled valence bands, which reside on the layer next to the hBN, acquire a moir\'e-periodic charge density whose electrostatic potential acts on the conduction electrons (Fig.~\ref{fig:schematic}). Using Hartree-Fock theory, time-dependent Hartree-Fock theory and multiband exact diagonalization, they showed that this ``moir\'e capacitor'' potential removes the instability of the anomalous Hall crystal and stabilizes the $C=1$ insulator and the fractional Chern insulators. Their calculations are for one orientation of the hBN, which they take to be the orientation of the devices in which the Chern insulators are observed.

The hBN can be aligned with the graphene in two inequivalent orientations, labeled $\xi=1$ and $\xi=0$, which are related by a $180^\circ$ rotation of the hBN. The two orientations have the same moir\'e period, with the boron and nitrogen atoms interchanged~\cite{moon2014,jung2014,herzog2024}. Huo \emph{et al.}~\cite{huo} realized both orientations in hexalayer devices fabricated on the two sides of a monolayer step in the hBN, across which the orientation reverses, and found the $C=1$ state at $\nu=1$ on both sides. Li \emph{et al.}~\cite{li} found that the orientation has a negligible influence on the integer and fractional Chern insulators that form when the electrons are on the side away from the moir\'e interface (the moir\'e-distant side). Uzan \emph{et al.}~\cite{uzan} inferred the orientation of published devices from the published transport data and found moir\'e-distant integer and fractional states in devices of both orientations. 

We ask whether the moir\'e capacitor potential stabilizes the Chern insulator at $\nu=1$ and the fractional Chern insulator at $\nu=2/3$ for both orientations of the hBN, as observed.

Two earlier calculations bear directly on this question. Both start from a Hamiltonian of the same form, given in Sec.~\ref{sec:red}, which contains all bands of the multilayer, the coupling of the hBN to the adjacent graphene layer, and the Coulomb interaction between electron densities measured relative to those of half-filled bands. They differ in how they treat the filled valence bands.

Kwan \emph{et al.}~\cite{kwan2023} kept the valence bands nearest to the gap as variational orbitals in the Hartree-Fock calculation. At a twist angle of $0.77^\circ$ they found that the $\nu=1$ insulator is predominantly a Chern insulator for $\xi=1$ and is topologically trivial ($C=0$) for $\xi=0$. They traced the difference to the charge density of the filled valence bands and noted that this dependence on orientation can be tested experimentally. They also considered a second Hamiltonian, in which the density is measured from that of the filled valence bands of the noninteracting model. With this choice the valence charge exerts no moir\'e potential on the conduction electrons, and the Chern number is the same for both orientations. Their time-dependent Hartree-Fock calculations were done for $\xi=1$.

Regnault \emph{et al.}~\cite{capacitor} instead held the valence bands fixed. In their treatment the valence electrons fill the bands of the noninteracting Hamiltonian, the modulation of their density is calculated to first order in the hBN coupling, and the conduction electrons move in the electrostatic potential $U(\mathbf r)$ of this modulation. This potential has the moir\'e period and is specified by a single amplitude $V_{\rm val}$ and a single phase $\psi_{\rm val}$. With the valence bands eliminated, the problem reduces to interacting conduction electrons in the potential $U$ and is small enough for exact diagonalization. Their Hartree-Fock phase diagram, which has period $120^\circ$ in $\psi_{\rm val}$, shows the Chern insulator in a window around $240^\circ$ and a trivial insulator outside this window. The value of $\psi_{\rm val}$ for $\xi=1$, $247^\circ$, lies inside the window. Their exact diagonalization was carried out at this value, and their time-dependent Hartree-Fock results are for the Chern insulator. They did not give the value of $\psi_{\rm val}$ for $\xi=0$.

We adopt the model of Ref.~\cite{capacitor} without change. The conduction electrons move in the potential $U$, interact through a gate-screened Coulomb interaction, and are restricted to one spin and one valley, as in the insulating solutions of that model. In Sec.~\ref{sec:pot} we calculate $V_{\rm val}$ and $\psi_{\rm val}$ for both orientations. For the rigid-lattice hBN coupling of Ref.~\cite{capacitor}, the potentials for the two orientations have the same amplitude and their phases differ by $153.1^\circ$. This phase difference is exact and, modulo the $120^\circ$ period of the potential, amounts to about $33^\circ$. We also give the potential for a coupling that includes lattice relaxation. In Sec.~\ref{sec:hf} we first derive the model from the full multiband Hamiltonian and state the approximations involved (Sec.~\ref{sec:red}). We then solve it at $\nu=1$ in Hartree-Fock theory as a function of $\psi_{\rm val}$, which yields the energies and Chern numbers of the competing insulators at the value of $\psi_{\rm val}$ for each orientation. We test the stability of the solutions for both orientations in time-dependent Hartree-Fock theory at every momentum of the Brillouin-zone mesh, and we repeat the test as a function of the interlayer potential. With both the coupling of Ref.~\cite{capacitor} and the relaxed coupling, the lowest-energy Hartree-Fock state is the Chern insulator for $\xi=1$ and a trivial insulator for $\xi=0$. For the \emph{ab initio} coupling amplitude, which is about one third of that used in Ref.~\cite{capacitor}, the two states are nearly degenerate over part of the range of phases. Finally, we carry out multiband exact diagonalization of the model at $\nu=1$ and $\nu=2/3$ for both orientations, with the procedure, parameters, and clusters of Ref.~\cite{capacitor} (Sec.~\ref{sec:ed} and Appendix~\ref{app:ed}). For $\xi=1$ we obtain the Chern insulator at $\nu=1$ and the fractional Chern insulator at $\nu=2/3$, as in Ref.~\cite{capacitor}. For $\xi=0$ the same calculation yields the trivial insulator at $\nu=1$ and a charge-density wave at $\nu=2/3$. At $\nu=1$ exact diagonalization agrees with Hartree-Fock theory for both orientations. We do not repeat the calculation of Ref.~\cite{kwan2023}, in which the valence bands are kept as variational orbitals.

\section{Imprinted potential}
\label{sec:pot}
\subsection{Model}
In valley $K$ the $L$-layer Hamiltonian in the basis $(l,\sigma)$, with layer index $l=0,\dots,L-1$ and sublattice index $\sigma=A,B$, is~\cite{herzog2024,capacitor}
\begin{align}
[H_0(\mathbf k)]_{l,l}&=v_F(k_x\sigma_x+k_y\sigma_y)+V\!\left(l-\tfrac{L-1}{2}\right)\nonumber\\
&\quad+V_{\rm tb}(\delta_{l,0}+\delta_{l,L-1})+h^{\rm ISP}_l,\nonumber\\
[H_0(\mathbf k)]_{l+1,l}&=\begin{pmatrix}-v_4k_+&t_1\\-v_3k_-&-v_4k_+\end{pmatrix},\nonumber\\
[H_0(\mathbf k)]_{l+2,l}&=\begin{pmatrix}0&0\\t_2&0\end{pmatrix},
\label{eq:H0}
\end{align}
with $k_\pm=k_x\pm ik_y$. Here $\sigma_x$ and $\sigma_y$ are Pauli matrices acting on the sublattice index, $v_F$ is the Dirac velocity, $t_1$, $v_3$, $v_4$, and $t_2$ are the interlayer hopping parameters, $V$ is the interlayer potential (the potential difference between adjacent layers), $V_{\rm tb}$ is an on-site energy of the two outer layers, and $h^{\rm ISP}_l$ denotes the layer- and sublattice-dependent on-site energies of Ref.~\cite{capacitor}. The moir\'e wave vectors are
\begin{align}
\mathbf q_1&=\frac{4\pi}{3a}\left[1-\frac{\mathcal R(-\theta)}{1+\eta}\right]\hat{\mathbf x},\qquad
\mathbf q_{j+1}=\mathcal R(\tfrac{2\pi}{3})\,\mathbf q_j,\nonumber\\
\mathbf g_1&=\mathbf q_2-\mathbf q_3,\qquad \mathbf g_{j+1}=\mathcal R(\tfrac{2\pi}{3})\,\mathbf g_j,
\label{eq:g}
\end{align}
where $a=0.246$~nm is the graphene lattice constant, $\eta=0.01673$ is the lattice mismatch, $\theta$ is the twist angle, and $\mathcal R(\phi)$ is the rotation by the angle $\phi$. The hBN acts on the adjacent layer through the moir\'e coupling~\cite{moon2014,jung2014,herzog2024,capacitor}
\begin{align}
H_M&=\delta_{l,0}\Big[V_1e^{i\psi}\sum_{j=1}^{3}e^{i\mathbf g_j\cdot\mathbf r}T_j+{\rm H.c.}\Big],\nonumber\\
T_j&=\begin{pmatrix}1&\omega^{-j}\\ \omega^{j+1}&\omega\end{pmatrix},
\label{eq:HM}
\end{align}
with amplitude $V_1$, phase $\psi$ and $\omega=e^{2\pi i/3}$; the uniform term of the coupling on layer $0$ is represented by $V_{\rm tb}$~\cite{capacitor}.

\subsection{Valence density and its potential}
Consider a moir\'e coupling on layer $0$ whose component at wave vector $\mathbf g_1$ is the sublattice matrix $M$. To first order in this coupling, the electron density of the filled valence bands on layer $0$ acquires the component $\rho_{-\mathbf g_1}e^{i\mathbf g_1\cdot\mathbf r}+{\rm c.c.}$, with~\cite{capacitor}
\begin{align}
\rho_{-\mathbf g_1}&=\sum_{st}M_{st}R_{st},\nonumber\\
R_{st}&=4\!\int\!\frac{d^{2}q}{(2\pi)^{2}}\sum_{m\in{\rm val}}\sum_{n\in{\rm con}}
\left[\frac{(b_n^{\dagger}a_m)\,a_{m,s}^{*}b_{n,t}}{\varepsilon_m(\mathbf q)-\varepsilon_n(\mathbf q-\mathbf g_1)}\right.\nonumber\\
&\qquad\left.+\frac{(\tilde b_m^{\dagger}\tilde a_n)\,\tilde a_{n,s}^{*}\tilde b_{m,t}}{\varepsilon_m(\mathbf q-\mathbf g_1)-\varepsilon_n(\mathbf q)}\right],
\label{eq:rho}
\end{align}
where $\varepsilon_m$ and $\varepsilon_n$ are the band energies of $H_0$, $a_m$ and $\tilde a_n$ are the layer-$0$ sublattice spinors of the eigenvectors at $\mathbf q$, $b_n$ and $\tilde b_m$ are the corresponding spinors at $\mathbf q-\mathbf g_1$. The sums run over the valence bands $m$ and the conduction bands $n$. The factor of $4$ accounts for spin and valley: the valence bands are filled in all four flavors, and the electrostatic potential of their charge acts on a conduction electron of any flavor. For the coupling of Eq.~(\ref{eq:HM}), $M=V_1e^{i\psi}T_1$ and
\begin{equation}
\rho_{-\mathbf g_1}=V_1e^{i\psi}\,I,\qquad I=\sum_{st}(T_1)_{st}R_{st}.
\label{eq:I}
\end{equation}
A sheet of electrons with density $\rho\,e^{i\mathbf g\cdot\mathbf r}$ at $z=0$ in a medium of dielectric constant $\epsilon_\perp$ produces a potential energy $e^{2}\rho\,e^{-|\mathbf g|z}e^{i\mathbf g\cdot\mathbf r}/(2\epsilon_0\epsilon_\perp|\mathbf g|)$ for an electron at height $z$. On the far layer, at $z=(L-1)d$ with interlayer spacing $d=0.33$~nm and $\epsilon_\perp=3$~\cite{capacitor}, the amplitude and phase of the potential are given by
\begin{equation}
V_{\rm val}\,e^{i\psi_{\rm val}}=\frac{e^{2}}{2\epsilon_0\epsilon_\perp|\mathbf g_1|}\;e^{-d(L-1)|\mathbf g_1|}\;\rho_{-\mathbf g_1},
\label{eq:Vval}
\end{equation}
and the potential is
\begin{equation}
U(\mathbf r)=2V_{\rm val}\sum_{j=1}^{3}\cos\!\left(\mathbf g_j\!\cdot\!\mathbf r+\psi_{\rm val}\right).
\label{eq:U}
\end{equation}

\subsection{Relation between the orientations}
\begin{figure}[tbp]
\includegraphics[width=\columnwidth]{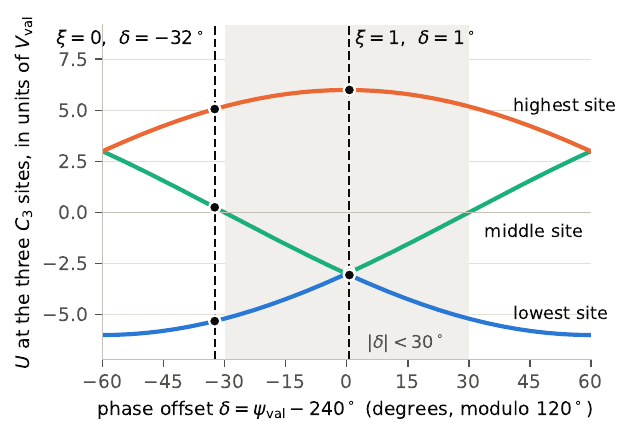}
\caption{Potential at the three $C_3$-symmetric sites, Eq.~(\ref{eq:sitesdelta}), in units of $V_{\rm val}$, as a function of the phase offset $\delta$: the highest (orange), middle (green), and lowest (blue) site. The shaded band marks $|\delta|<30^\circ$. The dashed lines and dots mark the two orientations for the pentalayer at $\theta=0.77^\circ$ and $V=30$~meV: $\xi=1$ at $\delta=+1^\circ$ and $\xi=0$ at $\delta=-32^\circ$, where the splitting of Eq.~(\ref{eq:split}) is $\Delta=5.6V_{\rm val}$.}
\label{fig:sites}
\end{figure}

The matrix $R_{st}$ of Eq.~(\ref{eq:rho}) does not depend on the orientation. With the rigid-lattice coupling of Ref.~\cite{capacitor} the orientation enters only through $\psi$, via the interchange of the boron and nitrogen on-site energies: $V_1=21$~meV for both orientations~\cite{capacitor}, with $\psi=16.55^\circ$ for $\xi=1$ and $\psi=-136.55^\circ$ for $\xi=0$~\cite{capacitor,herzog2024,kwan2023}. Equations~(\ref{eq:I}) and (\ref{eq:Vval}) then give
\begin{align}
V_{\rm val}(\xi=0)&=V_{\rm val}(\xi=1),\nonumber\\
\psi_{\rm val}(\xi=0)&=\psi_{\rm val}(\xi=1)-153.1^\circ .
\label{eq:shift}
\end{align}
Let $\mathbf a_{1,2}$ be the moir\'e lattice vectors dual to $\mathbf g_1$ and $\mathcal R(\pi/3)\mathbf g_1$. The cell has three $C_3$-symmetric sites, $\mathbf r_n=n(\mathbf a_1+2\mathbf a_2)/3$, at which the potential is
\begin{equation}
U_n=6V_{\rm val}\cos\!\left(\psi_{\rm val}+\frac{2\pi n}{3}\right),\qquad n=0,1,2 ,
\label{eq:sites}
\end{equation}
The shape of $U$ is therefore periodic in $\psi_{\rm val}$ with period $120^\circ$. Defining the phase offset $\delta=\psi_{\rm val}-240^\circ$ modulo $120^\circ$, we have
\begin{align}
U_1&=6V_{\rm val}\cos\delta,\nonumber\\
U_{0,2}&=-3V_{\rm val}\left(\cos\delta\mp\sqrt3\sin\delta\right),
\label{eq:sitesdelta}
\end{align}
up to a cyclic relabeling of the sites, and the potentials at the two lower sites differ by
\begin{equation}
\Delta=6\sqrt3\,V_{\rm val}\sin|\delta|,\qquad |\delta|\le60^\circ .
\label{eq:split}
\end{equation}
In addition to its extrema at the three $C_3$ sites, $U$ has three equivalent saddle points per cell, at energy
\begin{equation}
E_s=-2V_{\rm val}\cos3\psi_{\rm val}.
\label{eq:saddle}
\end{equation}
At $\delta=0$ the potential has one maximum and two degenerate minima per cell, and the minima form a honeycomb lattice. For $0<|\delta|<30^\circ$ the two minima are unequal, and the barrier between the shallower minimum and the saddle point is
\begin{equation}
E_s-U_{\rm shallow}=8V_{\rm val}\sin^{3}\!\left(\frac{\pi}{6}-|\delta|\right),
\label{eq:barrier}
\end{equation}
which vanishes at $|\delta|=30^\circ$. For $|\delta|>30^\circ$ the site of intermediate energy is a local maximum; there is then one minimum per cell, and the minima form a triangular lattice. Since $-153.1^\circ$ is equivalent to $-33.1^\circ$ modulo $120^\circ$, Eq.~(\ref{eq:shift}) maps a potential near $\delta=0$ onto one with $|\delta|\approx30^\circ$, where $\Delta\approx5V_{\rm val}$. For $26^\circ\le|\delta|<30^\circ$ the second minimum survives, but the barrier that separates it from the saddle point is smaller than $0.003\,V_{\rm val}$ (Fig.~\ref{fig:sites}).

\begin{figure*}[tbp]
\includegraphics[width=0.72\textwidth]{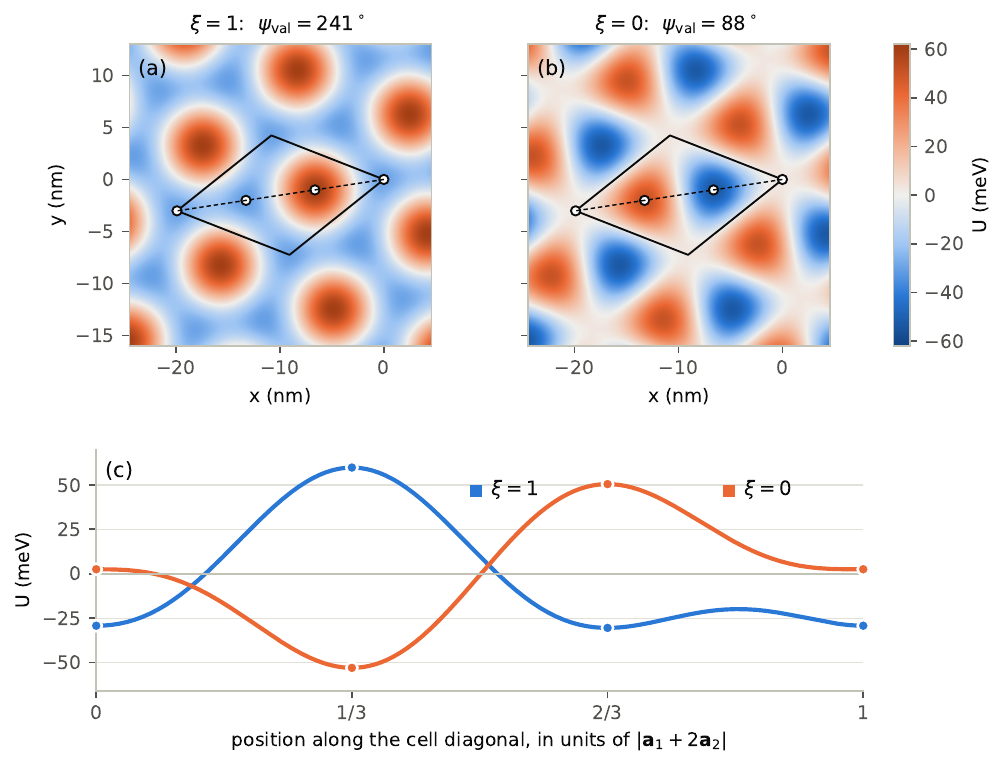}
\caption{Imprinted potential $U(\mathbf r)$ for the pentalayer at $\theta=0.77^\circ$ (moir\'e period $11.6$~nm) and $V=30$~meV, with $V_{\rm val}=10$~meV, for (a) $\xi=1$ and (b) $\xi=0$. The rhombus is one moir\'e cell. The circles on its long diagonal are the $C_3$ sites of Eq.~(\ref{eq:sites}); the two end circles represent the same site. (c) $U$ along this diagonal, starting from the right-hand circle, for $\xi=1$ (blue) and $\xi=0$ (orange). In the order in which the sites are met along the diagonal, the potential is $-29.3$, $+60$, and $-30.5$~meV for $\xi=1$, and $+3$, $-53$, and $+50$~meV for $\xi=0$. The lowest site for $\xi=0$ is the one at which the potential for $\xi=1$ has its maximum.}
\label{fig:maps}
\end{figure*}

\begin{figure}[tbp]
\includegraphics[width=\columnwidth]{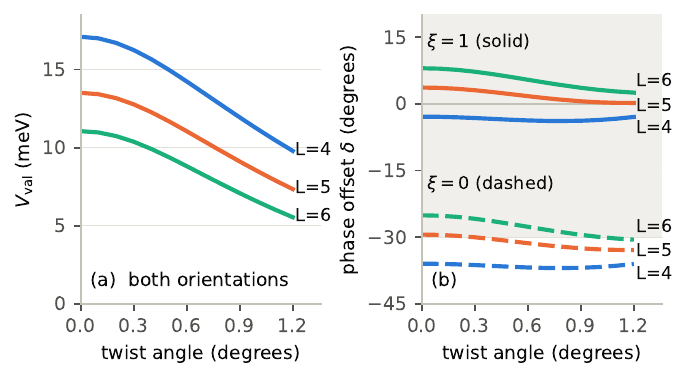}
\caption{Imprinted potential as a function of twist angle for $L=4$ (blue), $5$ (orange), and $6$ (green) layers at $V=30$~meV, calculated without $h^{\rm ISP}$. (a) Amplitude $V_{\rm val}$, which is the same for both orientations. (b) Phase offset $\delta$ for $\xi=1$ (solid) and $\xi=0$ (dashed). The shaded band marks $|\delta|<30^\circ$.}
\label{fig:theta}
\end{figure}

\subsection{Numerical values}
\begin{figure*}[tbp]
\includegraphics[width=0.9\textwidth]{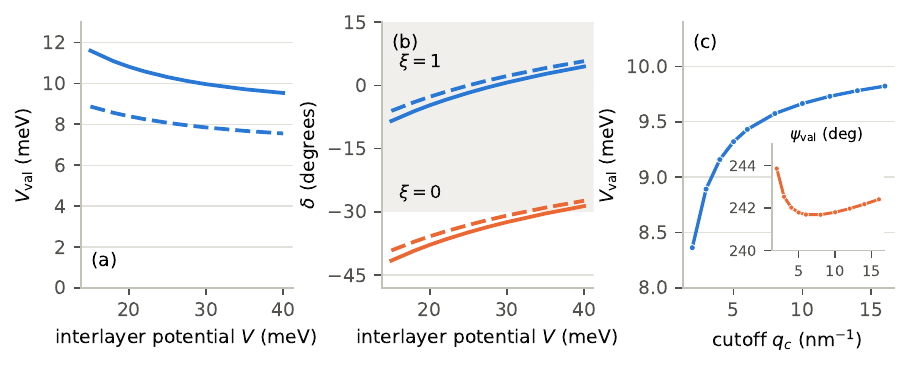}
\caption{Imprinted potential for the pentalayer at $\theta=0.77^\circ$. (a) $V_{\rm val}$ as a function of the interlayer potential $V$ for the \emph{ab initio} (solid) and interaction-renormalized (dashed) hopping parameters. (b) $\delta$ as a function of $V$ for $\xi=1$ (blue) and $\xi=0$ (orange), with the same line styles as in (a); the shaded band marks $|\delta|<30^\circ$. (c) $V_{\rm val}$ for $\xi=1$ at $V=30$~meV as a function of the momentum cutoff $q_c$ of Eq.~(\ref{eq:rho}), without extrapolation; the inset shows $\psi_{\rm val}$ in degrees. As $q_c$ increases from $2$ to $16$~nm$^{-1}$, $V_{\rm val}$ rises from $8.4$ to $9.8$~meV and $\psi_{\rm val}$ stays between $241.7^\circ$ and $243.9^\circ$.}
\label{fig:Vdep}
\end{figure*}

We evaluate the integral in Eq.~(\ref{eq:rho}) with the \emph{ab initio} hopping parameters of Refs.~\cite{herzog2024,capacitor} and $V_{\rm tb}=30$~meV, on grids of spacing $0.02$ to $0.04$~nm$^{-1}$ inside disks of radius $q_c$ between $2$ and $6$~nm$^{-1}$, and extrapolate the result linearly in $1/q_c$ to $q_c\to\infty$. For the pentalayer at $\theta=0.77^\circ$ and $\xi=1$ this gives $V_{\rm val}=9.96$~meV and $\psi_{\rm val}=240.7^\circ$ at $V=30$~meV, and $V_{\rm val}=10.8$~meV at $V=20$~meV. Reference~\cite{capacitor} obtained $V_{\rm val}=9.5$~meV and $\psi_{\rm val}=4.268$~rad ($244.5^\circ$) at $V=30$~meV, and $V_{\rm val}=10.2$~meV at $V=20$~meV; the differences, $5\%$ in the amplitude and $4^\circ$ in the phase, are comparable to the cutoff dependence shown in Fig.~\ref{fig:Vdep}(c).

Figure~\ref{fig:maps} shows the two potentials at $V=30$~meV, and Fig.~\ref{fig:theta} shows the dependence of $V_{\rm val}$ and $\delta$ on the twist angle for four, five, and six layers: $V_{\rm val}$ decreases with increasing twist angle and layer number, $\delta(\xi=1)$ stays within about $8^\circ$ of zero, and $\delta(\xi=0)$ lies between $-25^\circ$ and $-37^\circ$.

Both $V_{\rm val}$ and $\psi_{\rm val}$ depend on $V$ and, weakly, on the cutoff (Fig.~\ref{fig:Vdep}). Without extrapolation, $\psi_{\rm val}$ lies between $241.7^\circ$ and $243.9^\circ$ for cutoffs up to $16$~nm$^{-1}$, so the cutoff dependence leaves an uncertainty of about $4^\circ$ in $\psi_{\rm val}$. At $V=22$~meV we obtain $V_{\rm val}=10.6$~meV and $\psi_{\rm val}=236.6^\circ$ with the \emph{ab initio} hopping parameters, and $V_{\rm val}=8.3$~meV and $\psi_{\rm val}=238.4^\circ$ with the interaction-renormalized hopping parameters of Ref.~\cite{capacitor}. For $V$ between $22$ and $30$~meV, and counting also the phases reported in Ref.~\cite{capacitor}, $\delta$ lies between $-4^\circ$ and $+7^\circ$ for $\xi=1$ and between $-26^\circ$ and $-37^\circ$ for $\xi=0$. Over the range for $\xi=0$, $\Delta$ is between $4.6V_{\rm val}$ and $6.3V_{\rm val}$, which is about $50$~meV.

\begin{figure}[tbp]
\includegraphics[width=\columnwidth]{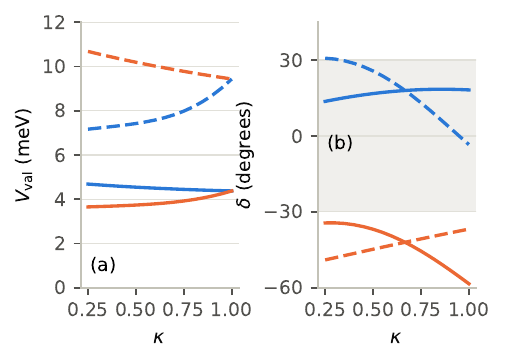}
\caption{Imprinted potential for the relaxed coupling, Eqs.~(\ref{eq:Tn}) and (\ref{eq:M}), as a function of $\kappa$ for the pentalayer at $\theta=0.77^\circ$ and $V=22$~meV with the \emph{ab initio} hopping parameters, for $r=t_{\rm N}/t_{\rm B}=0.5$ (solid) and $r=1$ (dashed). (a) $V_{\rm val}$ and (b) $\delta$, for $\xi=1$ (blue) and $\xi=0$ (orange). The shaded band is $|\delta|<30^\circ$.}
\label{fig:relaxed}
\end{figure}

\subsection{Relaxed coupling}
With lattice relaxation the graphene-hBN tunneling is $\tau(\mathbf r)=\sum_{n=1}^{3}\tau_ne^{i\mathbf q_n\cdot\mathbf r}$ with~\cite{uzan,bocarsly2024}
\begin{equation}
\tau_n=\begin{pmatrix}t_{X}&0\\0&t_{Y}\end{pmatrix}\begin{pmatrix}\kappa&\omega^{-n}\\ \omega^{n}&\kappa\end{pmatrix},
\label{eq:Tn}
\end{equation}
Here $X$ and $Y$ are the hBN atoms beneath the $A$ and $B$ carbon sublattices: $(X,Y)=({\rm B},{\rm N})$ for $\xi=0$ and $({\rm N},{\rm B})$ for $\xi=1$. The tunneling amplitudes are $t_{\rm B}=144$~meV and $t_{\rm N}=r\,t_{\rm B}$, and the factor $\kappa$ reduces the tunneling in the AA-stacked regions. The values $r=\kappa=0.5$ are taken from bilayer graphene on hBN~\cite{uzan,bocarsly2024}, and $r=\kappa=1$ is the rigid lattice. Eliminating the hBN to second order in the tunneling gives $H_M=-\tau^{\dagger}(\mathbf r)\,{\rm diag}(V_X,V_Y)^{-1}\,\tau(\mathbf r)$, where $V_{\rm B}=3.34$~eV and $V_{\rm N}=-1.40$~eV are the hBN on-site energies~\cite{moon2014,uzan}. In the gauge in which $r=\kappa=1$ reproduces $T_1$, the first-harmonic matrix of $H_M$ is
\begin{equation}
M=-\begin{pmatrix}\alpha\kappa^{2}+\beta\omega^{*}&\kappa(\alpha+\beta\omega^{*})\omega^{*}\\ \kappa(\alpha\omega+\beta)\omega&\alpha\omega+\beta\kappa^{2}\end{pmatrix},
\label{eq:M}
\end{equation}
with $\alpha=t_X^{2}/V_X$ and $\beta=t_Y^{2}/V_Y$. For $r=\kappa=1$ this is $M=V_1e^{i\psi}T_1$ with $V_1=18.7$~meV, $\psi=16.7^\circ$ for $\xi=1$, and $\psi=-136.7^\circ$ for $\xi=0$, close to the values of Ref.~\cite{capacitor}. The same elimination also gives a uniform term on layer $0$,
\begin{equation}
M_0=-3\begin{pmatrix}\alpha\kappa^{2}+\beta&0\\0&\alpha+\beta\kappa^{2}\end{pmatrix},
\label{eq:M0}
\end{equation}
which is $25.8$~meV on both sublattices for $r=\kappa=1$ and ${\rm diag}(-15.9,6.5)$~meV for $\xi=1$ at $r=\kappa=0.5$, with the two entries interchanged for $\xi=0$. We do not include $M_0$: the calculation below uses only the first-harmonic matrix $M$ and leaves the on-site energies of Eq.~(\ref{eq:H0}) unchanged. Inserting the matrix $M$ of Eq.~(\ref{eq:M}) at $r=\kappa=0.5$ into Eq.~(\ref{eq:rho}) gives the potential for the pentalayer at $\theta=0.77^\circ$ (Fig.~\ref{fig:relaxed}). For $V$ between $22$ and $30$~meV and both sets of hopping parameters, we find $V_{\rm val}$ between $3.4$ and $4.5$~meV and $\delta$ between $+17^\circ$ and $+19^\circ$ for $\xi=1$. For $\xi=0$ we find $V_{\rm val}$ between $2.9$ and $3.7$~meV and $\delta$ between $-33^\circ$ and $-37^\circ$. With relaxation the amplitudes for the two orientations are no longer equal, and the phases differ by about $53^\circ$ modulo $120^\circ$. The \emph{ab initio} amplitude $V_1\approx7.5$~meV~\cite{herzog2024,kwan2023}, used with the rigid-lattice phases, also gives a potential weaker than that of Ref.~\cite{capacitor}, with $V_{\rm val}$ between $2.9$ and $3.8$~meV at $V=22$~meV.

\section{Hartree-Fock theory and collective modes at $\nu=1$}
\label{sec:hf}
\subsection{Reduction to the conduction-band model}
\label{sec:red}
The model is derived in Ref.~\cite{capacitor} from the full multiband Hamiltonian,
\begin{align}
H_{\rm full}&=\sum c^{\dagger}(H_0+H_M)\,c+\frac{1}{2A}\sum_{\mathbf q,l,l'}V_{ll'}(\mathbf q)\,\delta\hat\rho_{\mathbf q,l}\,\delta\hat\rho_{-\mathbf q,l'},\nonumber\\
\delta\hat\rho_{\mathbf q,l}&=\sum_{\mathbf k,\sigma,f}\big(c^{\dagger}_{\mathbf k+\mathbf q,l\sigma f}\,c_{\mathbf k,l\sigma f}-\tfrac12\delta_{\mathbf q,0}\big),
\label{eq:full}
\end{align}
where $f$ labels the four spin and valley flavors, $A$ is the sample area, and $V_{ll'}(\mathbf q)$ is the Coulomb interaction between layers $l$ and $l'$. The term $-\tfrac12\delta_{\mathbf q,0}$ measures the density from that of half-filled bands; Ref.~\cite{kwan2023} calls this choice the average scheme. The many-body states are restricted to the form $O_{\rm con}|{\rm val}\rangle$, where $|{\rm val}\rangle$ is the Slater determinant of the filled valence bands of $H_0+H_M$ in all four flavors and $O_{\rm con}$ creates electrons in the conduction bands. In this space the Hamiltonian becomes, exactly and up to an additive constant~\cite{capacitor},
\begin{equation}
H_{\rm full}\;\to\;\bar H_0+{:}\bar H_{\rm int}{:}+\bar H_{\rm H}+\bar H_{\rm F},
\label{eq:proj}
\end{equation}
where the bar denotes projection onto the conduction bands, the colons denote normal ordering with respect to the empty conduction bands, $\bar H_{\rm F}$ is the exchange potential of the valence density matrix measured from that of half-filled bands, and $\bar H_{\rm H}$ is the electrostatic potential of the valence charge,
\begin{align}
\bar H_{\rm H}&=\sum_l\int\!d^{2}r\;U^{(l)}(\mathbf r)\,\hat n_l(\mathbf r),\nonumber\\
U^{(l)}(\mathbf r)&=\sum_{\mathbf G,l'}V_{ll'}(\mathbf G)\,\rho^{\rm val}_{-\mathbf G,l'}\,e^{i\mathbf G\cdot\mathbf r},
\label{eq:HH}
\end{align}
with $\rho^{\rm val}_{-\mathbf G,l'}=\langle{\rm val}|\delta\hat\rho_{-\mathbf G,l'}|{\rm val}\rangle/A$ the Fourier components of the valence density on layer $l'$ and $\hat n_l$ the density of conduction electrons on layer $l$. A Hartree-Fock treatment of the interaction ${:}\bar H_{\rm int}{:}$ together with the one-body Hamiltonian $\bar H_0+\bar H_{\rm H}+\bar H_{\rm F}$ is equivalent to a Hartree-Fock treatment of $H_{\rm full}$ in which the valence orbitals are held fixed at those of $H_0+H_M$.

We keep the approximations of Ref.~\cite{capacitor}. (i) The valence determinant does not respond to the conduction electrons, and its moir\'e density is taken to first order in $H_M$ with the bands of $H_0$, Eq.~(\ref{eq:rho}); the response is not screened self-consistently. (ii) The $\mathbf G=0$ term of Eq.~(\ref{eq:HH}) is absorbed into the interlayer potential $V$. (iii) The part of $\bar H_{\rm F}$ that does not depend on the moir\'e coupling is absorbed into the interaction-renormalized hopping parameters, and the part that is first order in the moir\'e coupling, which is below $0.1$~meV on the two layers farthest from the hBN~\cite{capacitor}, is dropped. (iv) In the moir\'e part of Eq.~(\ref{eq:HH}) only the first harmonics and the density of layer $0$ are kept, with $V_{ll'}(\mathbf g)=e^{2}e^{-|\mathbf g|d|l-l'|}/(2\epsilon_0\epsilon_\perp|\mathbf g|)$, and the value on the far layer, Eq.~(\ref{eq:Vval}), is applied to all layers. (v) The direct action of $H_M$ on the conduction bands is dropped. (vi) In ${:}\bar H_{\rm int}{:}$ the layer-resolved interaction is replaced by the gate-screened two-dimensional interaction of Eq.~(\ref{eq:int}) with $\epsilon_r=5$, whereas Eq.~(\ref{eq:Vval}) uses $\epsilon_\perp=3$. (vii) One flavor and the lowest $n_c$ conduction bands are kept, with $n_c=3$ unless stated otherwise, and the Hartree-Fock states are taken to have the moir\'e translation symmetry. The time-dependent Hartree-Fock equations below include only particle-hole excitations within the conduction bands of one flavor.

Approximation (iv) replaces $U^{(l)}\propto e^{|\mathbf g_1|d(L-1-l)}$ by its value on the far layer, $l=L-1$. According to Ref.~\cite{capacitor}, the resulting error is $2$ to $4$~meV in the $20$~meV splitting of the conduction bands. In the Hartree-Fock ground state for $\xi=1$ at $V_{\rm val}=8$~meV on the $12\times12$ mesh, the weight of the occupied band is $0.78$ on the far layer, $0.13$ on the next layer, and $0.09$ on the remaining three layers, which are nearer to the hBN; for $\xi=0$ the corresponding weights are $0.77$, $0.13$, and $0.10$. With $e^{|\mathbf g_1|d}=1.23$, the average of $U^{(l)}$ over these weights is $1.10$ times its value on the far layer for $\xi=1$ and $1.11$ times for $\xi=0$. This is equivalent to using $V_{\rm val}=8.8$ and $8.9$~meV, both of which lie inside the range of $8$ to $10$~meV studied below.

\begin{figure}[tbp]
\includegraphics[width=\columnwidth]{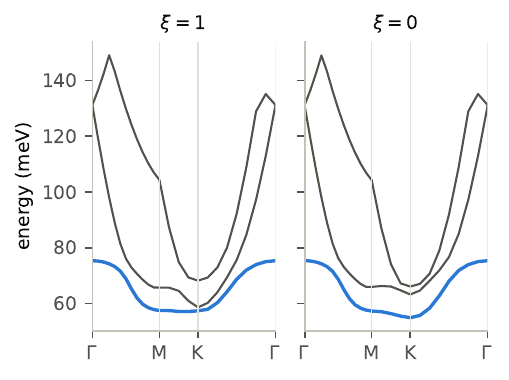}
\caption{Three lowest conduction bands of Eq.~(\ref{eq:Hsp}) along $\Gamma$--M--K--$\Gamma$ of the moir\'e Brillouin zone at $V_{\rm val}=8$~meV and $V=22$~meV, for $\xi=1$ (left; $\psi_{\rm val}=246.9^\circ$, $\delta=+6.9^\circ$) and $\xi=0$ (right; $\delta=-32.4^\circ$). The lowest band (blue) overlaps the two higher bands (gray) in energy, so band theory gives a metal at $\nu=1$ for both orientations.}
\label{fig:bands}
\end{figure}

\begin{figure*}[tbp]
\includegraphics[width=0.9\textwidth]{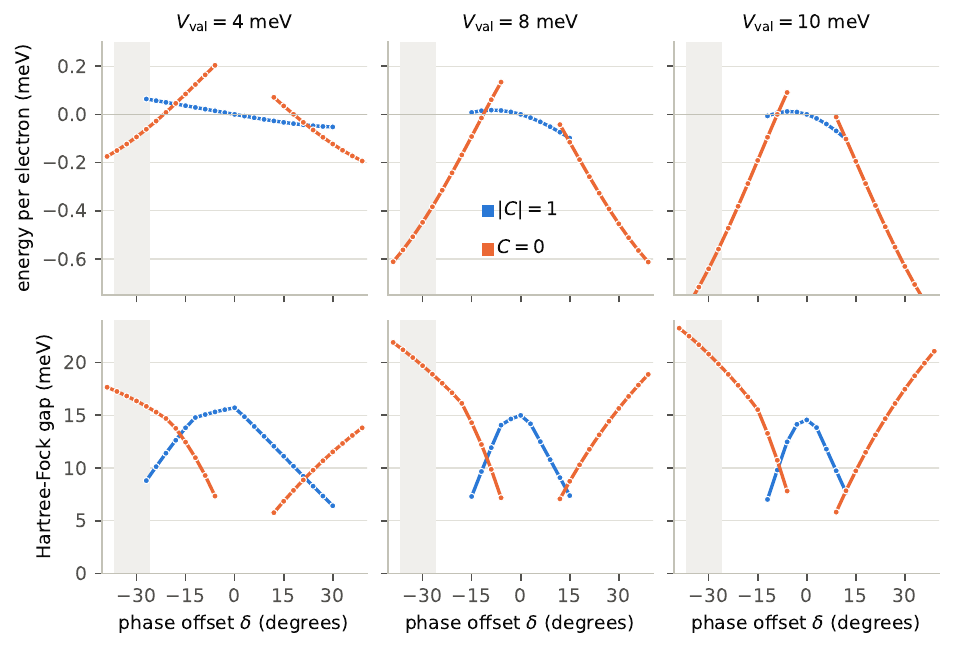}
\caption{Hartree-Fock solutions at $\nu=1$ as a function of $\delta$ on the $6\times6$ mesh at $V=22$~meV, for $V_{\rm val}=4$, $8$, and $10$~meV (left to right). Upper panels: energy per electron of the $|C|=1$ (blue) and $C=0$ (orange) solutions, measured from the $|C|=1$ energy at $\delta=0$. Each solution is obtained by continuation from the neighboring value of $\delta$ and is shown only where the iteration converges. Lower panels: the corresponding Hartree-Fock gaps. The shaded band is the range of $\delta$ for $\xi=0$, $-26^\circ$ to $-37^\circ$; the range for $\xi=1$ is $-4^\circ$ to $+7^\circ$.}
\label{fig:hf}
\end{figure*}

\subsection{Method}
We use the parameters of Ref.~\cite{capacitor} for the pentalayer at $\theta=0.77^\circ$: $V=22$~meV, $V_{\rm tb}=32$~meV, and the interaction-renormalized hopping parameters. Two values of $\delta$ are used for $\xi=0$. The Hartree-Fock examples use $\delta=-32.4^\circ$, the phase calculated in Sec.~\ref{sec:pot} at $V=30$~meV. The exact diagonalization uses $\delta=-26.2^\circ$, obtained by applying Eq.~(\ref{eq:shift}) to the $\psi_{\rm val}$ of Ref.~\cite{capacitor}. Hartree-Fock results at both values are given in Sec.~\ref{sec:xi0}. The potential of Eq.~(\ref{eq:U}) acts uniformly on all layers, so the single-particle Hamiltonian is
\begin{align}
H&=\sum_{\mathbf k,\mathbf G,\mathbf G'}c^{\dagger}_{\mathbf k+\mathbf G}\,\mathcal H_{\mathbf G\mathbf G'}(\mathbf k)\,c_{\mathbf k+\mathbf G'},\nonumber\\
\mathcal H_{\mathbf G\mathbf G'}&=H_0(\mathbf k+\mathbf G)\,\delta_{\mathbf G\mathbf G'}\nonumber\\
&\quad+V_{\rm val}\sum_{j=1}^{3}\big(e^{i\psi_{\rm val}}\delta_{\mathbf G,\mathbf G'+\mathbf g_j}+{\rm H.c.}\big),
\label{eq:Hsp}
\end{align}
where $\mathbf G$ runs over the moir\'e reciprocal-lattice vectors. We keep one spin and valley flavor and project the interaction onto the three lowest conduction bands of Eq.~(\ref{eq:Hsp}), which have states $\chi_{\mathbf k n}$ and energies $\varepsilon_n(\mathbf k)$ (Fig.~\ref{fig:bands}):
\begin{align}
H_{\rm int}&=\frac{1}{2A}\sum_{\mathbf Q}v(\mathbf Q):\!\hat n_{\mathbf Q}\,\hat n_{-\mathbf Q}\!:,\nonumber\\
v(\mathbf Q)&=\frac{e^{2}\tanh(|\mathbf Q|d_{\rm sc})}{2\epsilon_0\epsilon_r|\mathbf Q|},\nonumber\\
\hat n_{\mathbf Q}&=\sum_{\mathbf k}\Lambda^{\mathbf Q}_{mn}(\mathbf k)\,c^{\dagger}_{\mathbf k+\mathbf Q,m}c_{\mathbf k,n},\nonumber\\
\Lambda^{\mathbf Q}_{mn}(\mathbf k)&=\langle\chi_{\mathbf k+\mathbf Q,m}|e^{i\mathbf Q\cdot\mathbf r}|\chi_{\mathbf k,n}\rangle,
\label{eq:int}
\end{align}
with $\epsilon_r=5$ and gate distance $d_{\rm sc}=10$~nm~\cite{capacitor}. For a Slater determinant with the moir\'e translation symmetry and density matrix $D_{ab}(\mathbf k)=\langle c^{\dagger}_{\mathbf k b}c_{\mathbf k a}\rangle$, the mean-field Hamiltonian and the energy per electron are
\begin{align}
h(\mathbf k)&=\varepsilon(\mathbf k)+\frac{1}{A}\sum_{\mathbf G\neq0}v(\mathbf G)\,\Lambda^{\mathbf G}(\mathbf k)\,n_{-\mathbf G}\nonumber\\
&\quad-\frac{1}{A}\sum_{\mathbf Q}v(\mathbf Q)\,\Lambda^{\mathbf Q}(\mathbf k)^{\dagger}D(\mathbf k+\mathbf Q)\,\Lambda^{\mathbf Q}(\mathbf k),
\label{eq:hf}
\end{align}
\begin{align}
n_{\mathbf G}&=\langle\hat n_{\mathbf G}\rangle=\sum_{\mathbf k}{\rm tr}\,[\Lambda^{\mathbf G}(\mathbf k)D(\mathbf k)],\nonumber\\
E&=\frac{1}{N}\sum_{\mathbf k}{\rm tr}\Big[\tfrac12\big(\varepsilon(\mathbf k)+h(\mathbf k)\big)D(\mathbf k)\Big],
\label{eq:E}
\end{align}
with $N$ the number of moir\'e cells. At $\nu=1$, $D(\mathbf k)=\phi_{\mathbf k}\phi_{\mathbf k}^{\dagger}$, where $\phi_{\mathbf k}$ is the eigenvector of $h(\mathbf k)$ with the lowest eigenvalue. The Chern number of the filled band, $\Phi_{\mathbf k}=\sum_n\phi_{\mathbf k n}\chi_{\mathbf k n}$, is~\cite{fukui2005}
\begin{align}
C&=\frac{1}{2\pi}\sum_{\mathbf k}{\rm Im}\ln\!\big[u_1(\mathbf k)\,u_2(\mathbf k+\hat 1)\,u_1(\mathbf k+\hat 2)^{*}\,u_2(\mathbf k)^{*}\big],\nonumber\\
u_\mu(\mathbf k)&=\frac{\langle\Phi_{\mathbf k}|\Phi_{\mathbf k+\hat\mu}\rangle}{|\langle\Phi_{\mathbf k}|\Phi_{\mathbf k+\hat\mu}\rangle|},
\label{eq:chern}
\end{align}
where $\hat\mu$ ($\mu=1,2$) are the two elementary steps of the momentum mesh and the overlaps are taken between the cell-periodic parts. The sign of $C$ is fixed by the valley and we write $|C|=1$ for the Chern insulator. We iterate Eq.~(\ref{eq:hf}) to self-consistency on meshes of $6\times6$ to $18\times18$ momenta, starting from the lowest band of Eq.~(\ref{eq:Hsp}), from random states, and from the converged solutions at the neighboring value of the phase. The calculation is repeated with five bands on the $9\times9$ mesh. We keep plane waves with $|\mathbf G|\le4|\mathbf g_1|$ and umklapp momenta up to $3|\mathbf g_1|$ in the interaction; on the $18\times18$ mesh these cutoffs are $3|\mathbf g_1|$ and $2|\mathbf g_1|$, respectively. By the ground state we mean the lowest-energy Hartree-Fock solution found.

\begin{figure}[tbp]
\includegraphics[width=\columnwidth]{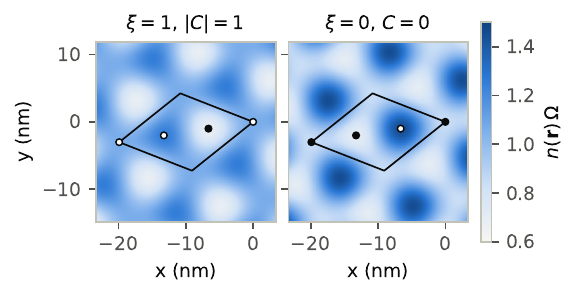}
\caption{Electron density $n(\mathbf r)$ of the Hartree-Fock ground states at $V_{\rm val}=8$~meV and $V=22$~meV on the $12\times12$ mesh, in units of the inverse cell area $1/\Omega$. Left: the $|C|=1$ insulator at $\delta=+6.9^\circ$ ($\xi=1$). Right: the $C=0$ insulator at $\delta=-32.4^\circ$ ($\xi=0$). The circles are the $C_3$ sites, open where $U<0$ and filled where $U>0$.}
\label{fig:density}
\end{figure}

\begin{figure}[tbp]
\includegraphics[width=\columnwidth]{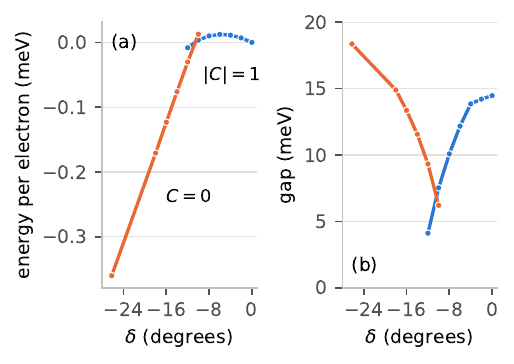}
\caption{Hartree-Fock solutions at $\nu=1$ on the $12\times12$ mesh at $V_{\rm val}=8$~meV and $V=22$~meV, followed by continuation from $\delta=0$ toward the value of $\delta$ for $\xi=0$. (a) Energy per electron of the $|C|=1$ (blue) and $C=0$ (orange) solutions, measured from the $|C|=1$ energy at $\delta=0$. (b) Hartree-Fock gaps. The leftmost $C=0$ point is at $\delta=-26.2^\circ$.}
\label{fig:cont}
\end{figure}

The collective modes are obtained from the time-dependent Hartree-Fock equations for particle-hole excitations of momentum $\mathbf q$ from the filled band ($h$) to the empty bands ($p$),
\begin{equation}
\begin{pmatrix}\mathcal A(\mathbf q)&\mathcal B(\mathbf q)\\-\mathcal B(\mathbf q)^{\dagger}&-\mathcal A(-\mathbf q)^{*}\end{pmatrix}\begin{pmatrix}\mathbf x\\\mathbf y\end{pmatrix}=\mathcal E\begin{pmatrix}\mathbf x\\\mathbf y\end{pmatrix},
\label{eq:tdhf}
\end{equation}
\begin{align}
\mathcal A_{ph,p'h'}&=\delta_{pp'}\delta_{hh'}(e_p-e_h)\nonumber\\&\quad+\langle ph'|v|hp'\rangle-\langle ph'|v|p'h\rangle,\nonumber\\
\mathcal B_{ph,p'h'}&=\langle pp'|v|hh'\rangle-\langle pp'|v|h'h\rangle ,\nonumber\\
\langle ab|v|cd\rangle&=\frac1A\sum_{\mathbf Q}v(\mathbf Q)\langle a|e^{i\mathbf Q\cdot\mathbf r}|c\rangle\nonumber\\&\qquad\times\langle b|e^{-i\mathbf Q\cdot\mathbf r}|d\rangle ,
\label{eq:AB}
\end{align}
with $e_p$ and $e_h$ the eigenvalues of $h(\mathbf k)$ and $\mathbf x$, $\mathbf y$ the particle-hole amplitudes. A Hartree-Fock state is locally stable when~\cite{thouless1960}
\begin{equation}
\mathcal S(\mathbf q)=\begin{pmatrix}\mathcal A(\mathbf q)&\mathcal B(\mathbf q)\\\mathcal B(\mathbf q)^{\dagger}&\mathcal A(-\mathbf q)^{*}\end{pmatrix}>0
\label{eq:S}
\end{equation}
for every $\mathbf q$ of the mesh. We write $s_{\min}$ for the lowest eigenvalue of $\mathcal S(\mathbf q)$ and $\mathcal E_{\min}$ for the lowest collective-mode energy, both taken over the mesh.

\begin{figure}[tbp]
\includegraphics[width=0.9\columnwidth]{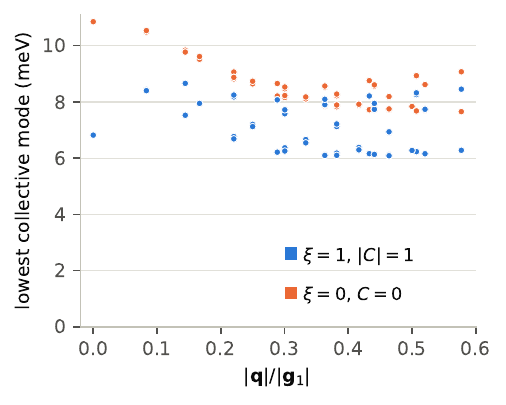}
\caption{Lowest collective-mode energy at each momentum $\mathbf q$ of the $12\times12$ mesh as a function of $|\mathbf q|/|\mathbf g_1|$, at $V_{\rm val}=8$~meV and $V=22$~meV, for the $|C|=1$ insulator at $\delta=+6.9^\circ$ (blue) and the $C=0$ insulator at $\delta=-32.4^\circ$ (orange).}
\label{fig:disp}
\end{figure}

\subsection{Dependence on the phase}
Figure~\ref{fig:hf} shows the energies and gaps of the $|C|=1$ and $C=0$ solutions as a function of $\delta$. The $|C|=1$ state is the ground state for $-18^\circ<\delta<22^\circ$ at $V_{\rm val}=4$~meV, $-11^\circ<\delta<14^\circ$ at $V_{\rm val}=8$~meV, and $-9^\circ<\delta<12^\circ$ at $V_{\rm val}=10$~meV. This window narrows as $V_{\rm val}$ increases~\cite{capacitor}. The electron density of the $|C|=1$ state is concentrated on the honeycomb lattice of minima of $U$ (Fig.~\ref{fig:density}). Outside the window the ground state is a $C=0$ insulator with the electrons in the deep minimum of $U$. On the $6\times6$ mesh the $|C|=1$ solution is no longer found beyond $|\delta|=15^\circ$ at $V_{\rm val}=8$~meV and beyond $12^\circ$ at $V_{\rm val}=10$~meV. On the $12\times12$ mesh at $V_{\rm val}=8$~meV (Fig.~\ref{fig:cont}) the two solutions cross in energy at $\delta=-10.6^\circ$; the gap of the $|C|=1$ solution falls from $14.5$~meV at $\delta=0$ to $4.1$~meV at $\delta=-12^\circ$, and this solution is not found at $\delta=-14^\circ$.

\begin{figure}[tbp]
\includegraphics[width=\columnwidth]{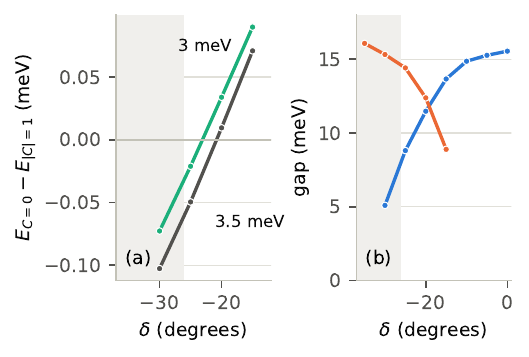}
\caption{Hartree-Fock solutions at $\nu=1$ for weak potentials on the $9\times9$ mesh at $V=22$~meV, with three conduction bands. (a) Energy difference per electron, $E_{C=0}-E_{|C|=1}$, as a function of $\delta$ for $V_{\rm val}=3$~meV (green) and $3.5$~meV (gray), over the range of $\delta$ in which both solutions exist; for positive values the Chern insulator is lower in energy. For $V_{\rm val}=3$~meV the $C=0$ insulator is lower in energy by $0.02$~meV at $\delta=-25^\circ$ and by $0.07$~meV at $-30^\circ$; for $V_{\rm val}=3.5$~meV it is lower by $0.05$ and $0.10$~meV at the same two values. (b) Hartree-Fock gaps of the $|C|=1$ (blue) and $C=0$ (orange) solutions at $V_{\rm val}=3.5$~meV. The shaded band is the range of $\delta$ for $\xi=0$.}
\label{fig:weak}
\end{figure}

\subsection{Orientation $\xi=1$}
For the parameters of Ref.~\cite{capacitor}, $V_{\rm val}=8$~meV and $\psi_{\rm val}=4\pi/3+0.12$~rad ($\delta=+6.9^\circ$), the ground state is a $|C|=1$ insulator with a Hartree-Fock gap of $10.7$~meV on the $12\times12$ mesh and $10.9$~meV on the $18\times18$ mesh. It is stable, with $\mathcal E_{\min}=6.1$~meV and $s_{\min}=3.4$~meV (Fig.~\ref{fig:disp}). For comparison, Ref.~\cite{capacitor} reported a Hartree-Fock gap of $10$~meV and a collective-mode gap of $5$ to $6$~meV. On the $9\times9$ mesh the gap is $14.5$~meV with five bands and $10.9$~meV with three. At $V_{\rm val}=0$ on the $6\times6$ mesh the $|C|=1$ state is the ground state but is unstable at finite momentum, with $s_{\min}=-1.2$~meV, as in Ref.~\cite{capacitor}.

\begin{figure}[tbp]
\includegraphics[width=\columnwidth]{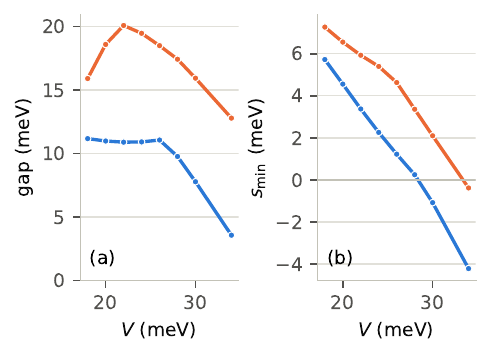}
\caption{Hartree-Fock gap and stability of the ground states at $\delta=+6.9^\circ$ ($\xi=1$, $|C|=1$, blue) and $\delta=-32.4^\circ$ ($\xi=0$, $C=0$, orange) as functions of the interlayer potential $V$, at $V_{\rm val}=8$~meV and $V_{\rm tb}=32$~meV on the $9\times9$ mesh. (a) Hartree-Fock gap. (b) Lowest eigenvalue $s_{\min}$ of the stability matrix, Eq.~(\ref{eq:S}); negative values indicate instability. For $\xi=1$, $s_{\min}$ falls from $5.7$~meV at $V=18$~meV to $0.25$~meV at $28$~meV and $-1.1$~meV at $30$~meV; for $\xi=0$ it is $2.1$~meV at $30$~meV and $-0.4$~meV at $34$~meV.}
\label{fig:vscan}
\end{figure}

\subsection{Orientation $\xi=0$}
\label{sec:xi0}
With the coupling of Ref.~\cite{capacitor}, $V_{\rm val}$ is between $8$ and $10$~meV and $\delta$ lies between $-26^\circ$ and $-37^\circ$; the value $\delta=-32.4^\circ$ is the one obtained in Sec.~\ref{sec:pot} at $V=30$~meV. On the $12\times12$ mesh at $V_{\rm val}=8$ and $10$~meV, for $\delta$ from $-26^\circ$ to $-37^\circ$, the only solution found from eight starting states is the $C=0$ insulator, with gaps of $18$ to $22$~meV. At $V_{\rm val}=8$~meV and $\delta=-32.4^\circ$ the gap on the $18\times18$ mesh is $20.0$~meV. The state is stable, with $\mathcal E_{\min}=7.7$~meV and $s_{\min}=5.9$~meV on the $12\times12$ mesh (Fig.~\ref{fig:disp}). At $\delta=-26.2^\circ$, the phase obtained by applying Eq.~(\ref{eq:shift}) to the $\psi_{\rm val}$ of Ref.~\cite{capacitor}, the gap is $18.4$~meV on the $12\times12$ mesh and $18.3$~meV on the $18\times18$ mesh, with $\mathcal E_{\min}=7.4$~meV and $s_{\min}=5.4$~meV. With five bands on the $9\times9$ mesh at $V_{\rm val}=8$~meV the $C=0$ insulator is again the only solution at $\delta=-24^\circ$ and $-32.4^\circ$, with gaps of $17.4$ and $19.9$~meV, respectively. At $\delta=+29^\circ$, the phase reached from $\delta=-4^\circ$ with the opposite sign of the shift, the ground state is also the $C=0$ insulator, so the result does not depend on the sign convention of Eq.~(\ref{eq:shift}).

For the weaker potentials of the relaxed coupling and the \emph{ab initio} amplitude, with $V_{\rm val}$ between $3$ and $3.5$~meV, the two solutions cross as $\delta$ is varied (Fig.~\ref{fig:weak}). With three bands on the $9\times9$ mesh the $|C|=1$ state is the ground state down to $\delta=-20^\circ$, the $C=0$ insulator is lower at $-25^\circ$ and $-30^\circ$, and at $-35^\circ$ it is the only solution found. At $-35^\circ$ its gap is $15.4$~meV and $\mathcal E_{\min}=3.1$~meV for $V_{\rm val}=3$~meV; for $V_{\rm val}=3.5$~meV they are $16.1$~meV and $3.7$~meV. With five bands at $V_{\rm val}=3.5$~meV the crossing moves from $-21^\circ$ to $-27^\circ$: the $|C|=1$ state is lower by $0.02$~meV per electron at $-25^\circ$, and the $C=0$ insulator is lower by $0.03$~meV per electron at $-30^\circ$ and by $0.09$~meV at $-35^\circ$. The relaxed coupling puts $\xi=0$ at $\delta$ between $-33^\circ$ and $-37^\circ$, where the $C=0$ insulator is the lower state at $V=22$~meV, but by less than $0.1$~meV per electron. The \emph{ab initio} amplitude with the rigid-lattice phases puts $\xi=0$ at $\delta$ between $-26^\circ$ and $-37^\circ$, a range that includes the crossing. The relaxed coupling puts $\xi=1$ at $\delta=+18^\circ$, where the ground state is the $|C|=1$ insulator and is stable: its gap is $8.7$~meV and $\mathcal E_{\min}=3.6$~meV at $V_{\rm val}=4$~meV, and $9.6$~meV and $3.1$~meV at $V_{\rm val}=3.5$~meV.

\subsection{Dependence on the interlayer potential}
Figure~\ref{fig:vscan} shows how the Hartree-Fock gap and the stability of the two ground states depend on $V$ at $V_{\rm val}=8$~meV. The $|C|=1$ insulator at $\delta=+6.9^\circ$ is stable at $V=22$~meV, the value used in Ref.~\cite{capacitor}, and becomes unstable at finite momentum between $V=28$ and $30$~meV. For the values obtained in Sec.~\ref{sec:pot} for $\xi=1$ ($V=30$~meV, $V_{\rm tb}=30$~meV, $V_{\rm val}=10$~meV, and $\delta=+1^\circ$), the $12\times12$ mesh gives a $|C|=1$ insulator with a gap of $10.9$~meV and $s_{\min}=-0.4$~meV, which is unstable at $69$ of the $144$ momenta. The $C=0$ insulator at $\delta=-32.4^\circ$ is stable up to $V=30$~meV and unstable at $34$~meV. At $V=30$~meV, $V_{\rm val}=10$~meV, and $\delta=-32^\circ$ on the $12\times12$ mesh it has a gap of $17.3$~meV and $s_{\min}=3.7$~meV. For the weak potentials, the solutions at $V=30$~meV and $V_{\rm tb}=30$~meV on the $9\times9$ mesh are unstable at finite momentum. At $V_{\rm val}=2.9$~meV and $\delta=-35^\circ$ the $C=0$ insulator, which is lower in energy by $0.26$~meV per electron, has $s_{\min}=-1.0$~meV, and the $|C|=1$ solution has $s_{\min}=-3.3$~meV. At $V_{\rm val}=3.5$~meV and $\delta=+18^\circ$ the $|C|=1$ ground state has $s_{\min}=-2.1$~meV.

\section{Exact diagonalization}
\label{sec:ed}
\begin{figure*}[!tb]
\includegraphics[width=0.8\textwidth]{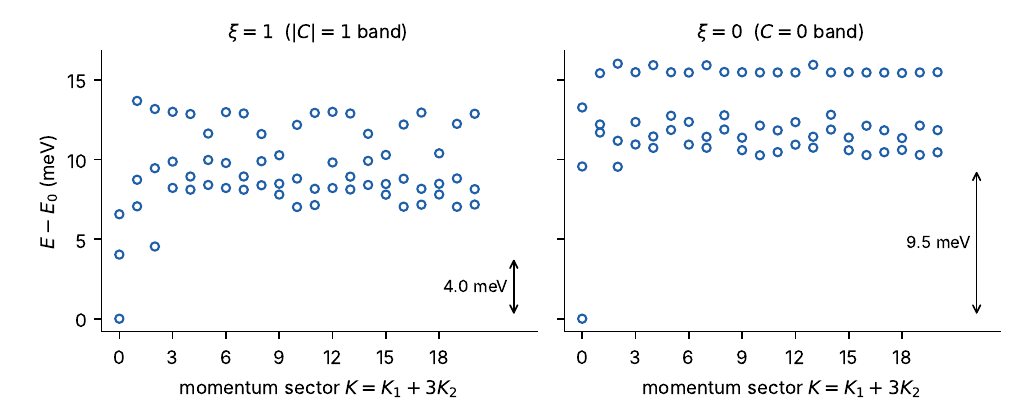}
\caption{Exact-diagonalization spectrum at $\nu=1$ on the 21-site cluster with truncation $(14,2;3,1)$, for $\xi=1$ (left) and $\xi=0$ (right). The three lowest energies in each momentum sector $K$ are shown, measured from the ground-state energy $E_0$. For both orientations there is a single ground state at $K=0$, in which the first Hartree-Fock band has an occupation above $0.97$ at every momentum. The arrows mark the many-body gap.}
\label{fig:ednu1}
\end{figure*}

\begin{figure*}[!tb]
\includegraphics[width=0.8\textwidth]{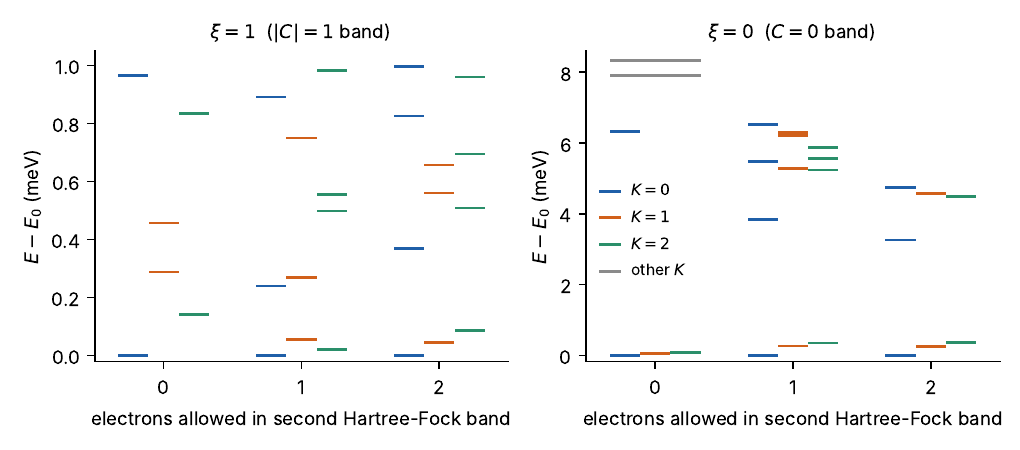}
\caption{Exact-diagonalization spectra at $\nu=2/3$ on the 21-site cluster with 14 electrons, for $\xi=1$ (left) and $\xi=0$ (right), with truncations $(14,2;n_2,0)$ in which at most $n_2=0$, $1$, or $2$ electrons are allowed in the second Hartree-Fock band. The levels are measured from the ground-state energy $E_0$ of each truncation and are displaced horizontally according to momentum sector: $K=0$ (blue), $K=1$ (orange), and $K=2$ (green). Gray levels belong to the other momentum sectors, which are shown for $n_2=0$ only; for $\xi=1$ they lie above the range shown. The vertical scales of the two panels differ. For $\xi=1$ three states separate from the rest when band mixing is allowed. For $\xi=0$ three states are separated from the rest by several meV at every truncation.}
\label{fig:ed21}
\end{figure*}

\begin{figure*}[!tb]
\includegraphics[width=0.8\textwidth]{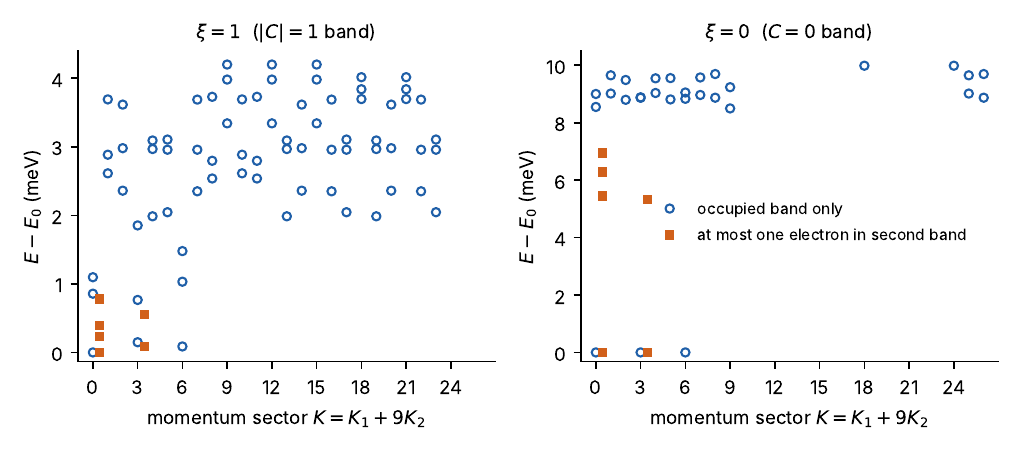}
\caption{Exact-diagonalization spectra at $\nu=2/3$ on the 27-site cluster with 18 electrons, for $\xi=1$ (left) and $\xi=0$ (right). Circles show the lowest energies in each computed momentum sector for the first Hartree-Fock band alone, truncation $(11,2;0,0)$; the sectors not shown are related by symmetry to computed ones. Squares, displaced to the right for visibility, show the sectors $K=0$ and $K=3$ with at most one electron in the second band, truncation $(11,2;1,0)$. Each set is measured from its own ground-state energy. A fractional Chern insulator has three low-lying states at $K=0$; the charge-density wave has one at each of $K=0$, $3$, and $6$. The vertical scales of the two panels differ.}
\label{fig:ed27}
\end{figure*}

We carry out (Appendix~\ref{app:ed}) multiband exact diagonalization of the model for both orientations, with the procedure, parameters, and clusters of Ref.~\cite{capacitor} ($V=22$~meV, $V_{\rm tb}=32$~meV, $V_{\rm val}=8$~meV, $\epsilon_r=5$, $d_{\rm sc}=10$~nm). The many-body Hamiltonian is written in the basis of the three bands of the $\nu=1$ Hartree-Fock solution on the cluster. The first of these, the band occupied at $\nu=1$, is kept in full, and at most $n_2$ electrons are allowed in the second band and $n_3$ in the third. We refer to the occupation of the second and third bands as band mixing. At $\nu=2/3$ we use up to $n_2=2$ on the 21-site cluster and $n_2=1$ on the 27-site cluster, and at $\nu=1$ we use $n_2=3$ and $n_3=1$ on the 21-site cluster. The two orientations differ only in the phase of the potential. For $\xi=1$ it is $\psi_{\rm val}=4\pi/3+0.12$~rad ($\delta=+6.9^\circ$). For $\xi=0$ it is the phase obtained in Sec.~\ref{sec:hf} by applying Eq.~(\ref{eq:shift}) to the $\psi_{\rm val}$ of Ref.~\cite{capacitor}, $\delta=-26.2^\circ$. Table~\ref{tab:ed} summarizes the results, Figs.~\ref{fig:ednu1}--\ref{fig:ed27} show the spectra, and Appendix~\ref{app:ed} describes the calculation.

\begin{table*}[tbp]
\caption{Ground state of the model with the parameters of Ref.~\cite{capacitor}, from Hartree-Fock theory and from exact diagonalization. Each entry states whether the ground state is a Chern insulator (at $\nu=1$) or a fractional Chern insulator (at $\nu=2/3$), and names the state found when it is not. The exact diagonalization at $\nu=1$ is carried out with $n_2=3$ and $n_3=1$; at $\nu=2/3$, $n_2$ is the maximum number of electrons allowed in the second Hartree-Fock band. ``Competing'' means that the fractional Chern insulator and the charge-density wave compete at that truncation. A dash marks a truncation that was not computed. Reference~\cite{capacitor} treats $\xi=1$ only. CDW denotes a charge-density wave with a tripled moir\'e cell. On the 21-site cluster the charge-density wave and the fractional Chern insulator have the same momenta, and the identification of the charge-density wave for $\xi=0$ rests on the $C=0$ character of the band and on the results for the 27-site cluster.}
\label{tab:ed}
\begin{ruledtabular}
\begin{tabular}{llccc}
Filling&Calculation&Ref.~\cite{capacitor}, $\xi=1$&This work, $\xi=1$&This work, $\xi=0$\\
\hline
$\nu=1$&Hartree-Fock&Yes&Yes&No (trivial)\\
&Exact diagonalization, 21-site cluster&Yes&Yes&No (trivial)\\
\hline
$\nu=2/3$&Exact diagonalization, 21-site cluster, $n_2=0$&No (no gap)&No (no gap)&No (CDW)\\
&Exact diagonalization, 21-site cluster, $n_2=1$&Yes&Yes&No (CDW)\\
&Exact diagonalization, 21-site cluster, $n_2=2$&Yes&Yes&No (CDW)\\
&Exact diagonalization, 21-site cluster, $n_2=3$ to $6$&Yes&---&---\\
&Exact diagonalization, 27-site cluster, $n_2=0$&No (CDW)&No (CDW)&No (CDW)\\
&Exact diagonalization, 27-site cluster, $n_2=1$&No (competing)&No (competing)&No (CDW)\\
&Exact diagonalization, 27-site cluster, $n_2=3$ and $4$&Yes&---&---\\
\end{tabular}
\end{ruledtabular}
\end{table*}

For $\xi=1$ our conclusions agree with those of Ref.~\cite{capacitor} at every truncation computed in both works. At $\nu=1$ the ground state is the Chern insulator of Hartree-Fock theory, with a many-body gap of $4.0$~meV, consistent with the $4$~meV of Ref.~\cite{capacitor}. At $\nu=2/3$ the first Hartree-Fock band alone does not give a fractional Chern insulator on either cluster. On the 21-site cluster the fractional Chern insulator appears once electrons are allowed in the second band, with three nearly degenerate ground states at the expected momenta, separated by a gap from the other states. On the 27-site cluster with at most one electron in the second band the fractional Chern insulator and the charge-density wave compete, as they do at this truncation in Ref.~\cite{capacitor}, where the fractional Chern insulator is established at larger band mixing.

For $\xi=0$ the results differ from those for $\xi=1$ at both fillings. At $\nu=1$ the ground state is the trivial insulator of Hartree-Fock theory, with the $C=0$ Hartree-Fock band more than $97\%$ occupied at every momentum and a many-body gap of $9.5$~meV. At $\nu=2/3$ the ground state is a charge-density wave in the $C=0$ band on both clusters, with and without band mixing. Its gap is $3$ to $8$~meV, at least ten times the gap of the fractional Chern insulator for $\xi=1$. Our exact diagonalization is consistent with our Hartree-Fock results for both orientations and with the exact diagonalization of Ref.~\cite{capacitor} for $\xi=1$.

We have not extended the band mixing for $\xi=0$ beyond these truncations, and the results show that larger truncations are unnecessary. The $\nu=2/3$ state forms in the band occupied at $\nu=1$. Exact diagonalization with band mixing shows that the $\nu=1$ state is topologically trivial, and its gap is more than twice that of the Chern insulator for $\xi=1$. For $\xi=1$ the fractional Chern insulator forms in a band that already has $|C|=1$, and band mixing decides its competition with the charge-density wave, because the low-lying states obtained with the first Hartree-Fock band alone lie within $1$~meV of one another. For $\xi=0$ there is no Chern band to start from, and the charge-density wave is separated from all other states by several meV, so a correction of the size that decides the ground state for $\xi=1$ does not change the ground state for $\xi=0$. On the 21-site cluster the gap above the charge-density wave is $6.2$~meV for $n_2=0$, $3.5$~meV for $n_2=1$, and $2.9$~meV for $n_2=2$, so the reduction from $n_2=1$ to $2$ is one fifth of the reduction from $n_2=0$ to $1$. On the 27-site cluster, where a fractional Chern insulator requires three low-lying states at zero momentum, the second state at zero momentum lies $5.4$~meV above the first for $n_2=1$.

\section{Discussion}
\label{sec:disc}
For $\xi=1$ the imprinted potential has a honeycomb lattice of nearly degenerate minima and the $|C|=1$ insulator is the Hartree-Fock ground state, stable at $V=22$~meV, as in Ref.~\cite{capacitor}. For $\xi=0$ the shifted valence charge produces a potential with one deep minimum per cell, the electrons localize in it, and the Hartree-Fock ground state is a trivial insulator, stable at $V=22$~meV. The Chern numbers for the two orientations agree with those that Kwan \emph{et al.}~\cite{kwan2023} obtained at $0.77^\circ$ from a Hamiltonian of the same form, with valence bands as variational orbitals, a layer-resolved interaction and the \emph{ab initio} coupling amplitude. In the model of Ref.~\cite{capacitor} this dependence on orientation follows from Eq.~(\ref{eq:shift}). For the relaxed coupling the trivial insulator for $\xi=0$ is lower by less than $0.1$~meV per electron, and for the weaker \emph{ab initio} amplitude the two states are nearly degenerate over part of the range of phases.

Experiments show no such dependence on orientation. The hexalayer devices of the two orientations in Ref.~\cite{huo}, with twist angles $0.42^\circ$ and $0.63^\circ$, both show the $C=1$ state at $\nu=1$, and Refs.~\cite{li,uzan} found the integer and fractional Chern insulators for both orientations. Our calculations are for the pentalayer at $\theta=0.77^\circ$. For the hexalayer with $\xi=0$ at $V=30$~meV, the method of Sec.~\ref{sec:pot} gives $V_{\rm val}=9.8$~meV and $\delta=-27^\circ$ at $\theta=0.42^\circ$, and $V_{\rm val}=8.6$~meV and $\delta=-28^\circ$ at $\theta=0.63^\circ$.

With the potential of Ref.~\cite{capacitor} we find no Chern-insulator solution at $\nu=1$ for $\xi=0$, and the trivial insulator is stable at every momentum of the mesh at $V=22$~meV. Without the potential the lowest-energy Hartree-Fock solution is the anomalous Hall crystal with $|C|=1$, which is unstable at finite momentum. The imprinted potential for $\xi=0$ therefore acts against the Chern insulator, whereas that for $\xi=1$ stabilizes it.

Hartree-Fock theory alone is not reliable for this problem. Reference~\cite{huo} found that it gives a twist-angle dependence of the $\nu=1$ state opposite to the measured one, and that correlation energies from truncated exact diagonalization and the generalized random-phase approximation on a 21-site cluster can reverse the Hartree-Fock ordering of the Chern and trivial insulators for some parameters; correlation corrections to Hartree-Fock theory are large in these systems~\cite{yu2025,lu2026}. For the weak potentials, the energy difference that a correlation correction must overcome for $\xi=0$ is $0.02$ to $0.1$~meV per electron. With the potential of Ref.~\cite{capacitor}, in contrast, the Chern insulator is not found as a Hartree-Fock solution for $\xi=0$, and the exact diagonalization of Sec.~\ref{sec:ed}, which contains these correlations on the 21-site cluster, leaves the Hartree-Fock result unchanged for both orientations.

The exact diagonalization of Ref.~\cite{capacitor} finds the Chern insulator and the fractional Chern insulator in the potential for $\xi=1$, and ours reproduces both. The same calculation with the potential for $\xi=0$, Eqs.~(\ref{eq:U}) and (\ref{eq:shift}), gives a trivial insulator at $\nu=1$ and a charge-density wave at $\nu=2/3$ (Table~\ref{tab:ed}). The model with the parameters of Ref.~\cite{capacitor} gives the integer and fractional Chern insulators for $\xi=1$ but not for $\xi=0$, and it therefore does not account for the observations for $\xi=0$. Our calculations do not exclude other parameters or other forms of the hBN coupling. A local measurement of the moir\'e potential on the far layer in devices of known orientation would test Eq.~(\ref{eq:shift}) directly.

\section{Conclusion}
\label{sec:conc}
We have calculated the moir\'e potential that the filled valence bands of rhombohedral graphene on hBN imprint on the conduction electrons for both orientations of the hBN, and we have solved the resulting model for the pentalayer at $\theta=0.77^\circ$ in Hartree-Fock and time-dependent Hartree-Fock theory at $\nu=1$ and by exact diagonalization at $\nu=1$ and $\nu=2/3$. For the rigid-lattice coupling, reversing the orientation of the hBN leaves the amplitude of the potential unchanged and shifts its phase by $153.1^\circ$. This shift replaces the two degenerate minima of the moir\'e cell with a single deep minimum at the site of the former maximum, about $5V_{\rm val}$ below the next-lowest site. For $\xi=1$ the lowest-energy Hartree-Fock state is the $|C|=1$ insulator, in agreement with Ref.~\cite{capacitor}; it is stable for interlayer potentials up to $28$~meV. For $\xi=0$ the lowest-energy Hartree-Fock state is a trivial insulator, both for the hBN coupling of Ref.~\cite{capacitor} and for a relaxed coupling; for the relaxed coupling it lies below the Chern insulator by less than $0.1$~meV per electron. With the coupling of Ref.~\cite{capacitor} the trivial insulator is stable for interlayer potentials up to $30$~meV. The Chern numbers for the two orientations agree with the Hartree-Fock calculation of Ref.~\cite{kwan2023} at $\theta=0.77^\circ$, which uses a Hamiltonian of the same form and keeps valence bands as variational orbitals. For the weaker \emph{ab initio} coupling amplitude the two states are nearly degenerate over part of the range of phases. Experimentally, the Chern insulator is observed for both orientations~\cite{huo,li,uzan}. In mean-field theory the moir\'e capacitor yields it for one of them and yields the trivial insulator for the other. Exact diagonalization of the model with the parameters of Ref.~\cite{capacitor}, carried out identically for the two orientations, gives the same result. For $\xi=1$ we obtain the Chern insulator at $\nu=1$ and the fractional Chern insulator at $\nu=2/3$, in agreement with Ref.~\cite{capacitor}. For $\xi=0$ we obtain the trivial insulator at $\nu=1$, with a many-body gap more than twice that of the Chern insulator for $\xi=1$, and a charge-density wave at $\nu=2/3$, with a gap of several meV that persists with band mixing. Given the Hartree-Fock, time-dependent Hartree-Fock and exact-diagonalization results, there is no reason to expect a Chern insulator or a fractional Chern insulator for $\xi=0$ in the model with the parameters of Ref.~\cite{capacitor}. The possibility that different models and parameters could provide universal results in both orientations cannot be ruled out, and the moir\'e capacitor remains an appealing scenario for the Chern insulator properties of rhombohedral graphene. But at this point it remains unable to explain the universal observation of the quantum anomalous Hall and fractional quantum anomalous Hall effects in both orientations of rhombohedral graphene.

\emph{Note added.} After this manuscript was completed, Professor Kai Sun brought to our attention a paper by Qiao \emph{et al.}~\cite{qiao2026} that predates Ref.~\cite{capacitor}. Keeping the valence bands in the Hartree-Fock calculation and using the same hBN coupling, they find for the pentalayer at $0.77^\circ$ a Chern insulator for one orientation of the hBN and a trivial insulator for the other, and they attribute the difference to the charge of the valence bands. Our Hartree-Fock results agree with theirs.

\begin{acknowledgments}
This work is supported by the Laboratory for Physical Sciences. The authors take responsibility for the work, and acknowledge AI assistance from Claude Fable 5 and GPT Astra 6 for help with numerics/figures/checks/edits. The authors thank the following colleagues for helpful communications on this work: Yang-Zhi Chou, Jay Deep Sau, T. Senthil, Kai Sun, Fengcheng Wu, and Jiabin Yu.
\end{acknowledgments}

\appendix
\section{Details of the exact diagonalization}
\label{app:ed}
\subsection{Method}
The calculation follows Appendix C of Ref.~\cite{capacitor}. The Hamiltonian is that of Sec.~\ref{sec:hf}: electrons of one spin and valley in the three lowest conduction bands of Eq.~(\ref{eq:Hsp}), with the interaction of Eq.~(\ref{eq:int}), at $V=22$~meV, $V_{\rm tb}=32$~meV, $V_{\rm val}=8$~meV, $\epsilon_r=5$ and $d_{\rm sc}=10$~nm. The phase is $\psi_{\rm val}=4\pi/3+0.12$~rad ($246.9^\circ$) for $\xi=1$. For $\xi=0$ it is smaller by $153.1^\circ$, so that $\delta=-26.2^\circ$. 

The clusters have $N_1\times N_2$ momenta $\mathbf k=k_1\mathbf f_1/N_1+k_2\mathbf f_2/N_2$, where $\mathbf f_i=\sum_j\tilde n_{ij}\mathbf b_j$, the $\mathbf b_j$ are the moir\'e reciprocal-lattice vectors, and $k_i=0,\dots,N_i-1$. The 21-site cluster is $3\times7$ with $(\tilde n_{11},\tilde n_{12},\tilde n_{21},\tilde n_{22})=(1,1,1,2)$ and the 27-site cluster is $9\times3$ with $(1,-2,0,1)$~\cite{capacitor}. The total momentum of a many-body state, $(K_1,K_2)$ with $K_i$ the sum of the $k_i$ of the electrons modulo $N_i$, is labeled by $K=K_1+N_1K_2$.

The Hartree-Fock equations at $\nu=1$ are first solved on the cluster. For $\xi=1$ the occupied band has $|C|=1$ and the Hartree-Fock gap is $15.9$~meV on the 21-site cluster and $13.5$~meV on the 27-site cluster; for $\xi=0$ the occupied band has $C=0$ and the gap is $19.6$ and $18.7$~meV on the same two clusters. The many-body Hamiltonian is then written in the basis of the three Hartree-Fock bands, the first being the occupied one. The first band is kept at every momentum. The second band is kept only at the $n_2^{\rm orb}$ momenta at which its expectation value of the one-body Hamiltonian, Eq.~(\ref{eq:Hsp}), is lowest, and the third band at the $n_3^{\rm orb}$ momenta selected in the same way. At most $n_2$ electrons are allowed in the second band and $n_3$ in the third. A truncation is denoted $(n_2^{\rm orb},n_3^{\rm orb};n_2,n_3)$~\cite{capacitor}. The lowest eigenvalues in each momentum sector are obtained by the Lanczos method. All momentum sectors are computed at $\nu=1$ and for $(14,2;0,0)$; for $(14,2;1,0)$ and $(14,2;2,0)$ the computed sectors are $K=0$, $1$ and $2$, and for $(11,2;1,0)$ they are $K=0$ and $3$. The largest sectors have dimension $1.4\times10^{6}$ on the 21-site cluster, for $(14,2;2,0)$, and $3.6\times10^{6}$ on the 27-site cluster, for $(11,2;1,0)$.

A fractional Chern insulator at $\nu=2/3$ has three nearly degenerate ground states separated by a gap from the other states. On the 21-site cluster they are at $K=0,1,2$, which are also the momenta of a charge-density wave with a tripled cell. On the 27-site cluster the momenta of the two states differ: the fractional Chern insulator has three states at $K=0$, and the charge-density wave has one state at each of $K=0,3,6$~\cite{capacitor}. The spread is the energy difference between the highest and the lowest of the three states, and the gap is the energy difference between the highest of the three and the next state. At $\nu=1$ the many-body gap is the energy of the first excited state above the ground state.

\subsection{Results at $\nu=1$}
Figure~\ref{fig:ednu1} shows the spectrum of the 21-site cluster with 21 electrons and truncation $(14,2;3,1)$ in all 21 momentum sectors. For both orientations there is a single ground state at $K=0$. In this state the first Hartree-Fock band has an occupation above $0.97$ at every momentum, and the other two bands together hold $0.39$ of the 21 electrons for $\xi=1$ and $0.36$ for $\xi=0$. The ground state is the Chern insulator for $\xi=1$ and the trivial insulator for $\xi=0$. The many-body gap is $4.0$~meV for $\xi=1$, consistent with the $4$~meV of Ref.~\cite{capacitor}, and $9.5$~meV for $\xi=0$.

\subsection{Results at $\nu=2/3$ on the 21-site cluster}
Figure~\ref{fig:ed21} shows the low-energy levels of 14 electrons on the 21-site cluster for truncations $(14,2;n_2,0)$ with $n_2=0$, $1$ and $2$. For $\xi=1$ and $n_2=0$ there are six low-lying states within $1$~meV of one another and no gap. For $n_2=1$, three states at $K=0$, $1$, and $2$ separate from the rest; their spread is $0.06$~meV and the gap to the fourth state is $0.18$~meV. For $n_2=2$ the spread is $0.09$~meV and the gap grows to $0.28$~meV. These are the states that Ref.~\cite{capacitor} identified, at larger band mixing, as a fractional Chern insulator from the particle entanglement spectrum; the energy spectra of Ref.~\cite{capacitor} show gaps of about $0.4$ and $0.5$~meV at $n_2=1$ and $2$.

For $\xi=0$ there are three states at $K=0,1,2$ separated from the rest at every truncation. For $n_2=0$, $1$, and $2$ their spread is $0.07$, $0.35$, and $0.37$~meV, and the gap above them is $6.2$, $3.5$, and $2.9$~meV. These states are in the $C=0$ band, and their gap is at least ten times that of the fractional Chern insulator for $\xi=1$. The results for the 27-site cluster identify them as a charge-density wave.

\subsection{Results at $\nu=2/3$ on the 27-site cluster}
Figure~\ref{fig:ed27} shows the spectra of 18 electrons on the 27-site cluster. For $\xi=0$ and the first Hartree-Fock band alone, truncation $(11,2;0,0)$, there is one state at each of $K=0$, $3$ and $6$, degenerate to within $0.001$~meV, followed by a gap of $8.5$~meV. With at most one electron in the second band, truncation $(11,2;1,0)$, the lowest states at $K=0$ and $K=3$ are $0.003$~meV apart, and the next state is $5.4$~meV higher at $K=0$ and $5.3$~meV higher at $K=3$. There is one low-lying state at $K=0$, not three, and the ground state for $\xi=0$ at $\nu=2/3$ is therefore a charge-density wave, with and without band mixing.

For $\xi=1$ and the first Hartree-Fock band alone there are three states at $K=0$, $3$, and $6$ within $0.15$~meV of one another, separated by a gap of $0.62$~meV from the next state; this is the charge-density wave found in Ref.~\cite{capacitor} for that band alone. With at most one electron in the second band the four lowest states at $K=0$ are at $0$, $0.23$, $0.40$ and $0.78$~meV and the lowest state at $K=3$ is at $0.09$~meV. The fractional Chern insulator and the charge-density wave compete at this truncation, as in Ref.~\cite{capacitor}, where the three states at $K=0$ separate from the rest at larger $n_2$.

\end{document}